\documentclass[11pt,a4paper]{article}

\usepackage[utf8]{inputenc}
\usepackage[T1]{fontenc}
\usepackage{lmodern}
\usepackage[margin=1in]{geometry}
\usepackage{hyperref}
\usepackage{xcolor}
\usepackage{listings}
\usepackage{booktabs}
\usepackage{enumitem}

\lstdefinelanguage{JavaScriptEsx}{
  keywords={async, await, function, const, let, var, return, new, type},
  keywordstyle=\color{blue!60!black},
  ndkeywords={string, IO, Result},
  ndkeywordstyle=\color{purple!60!black},
  comment=[l]{//},
  morecomment=[s]{/*}{*/},
  commentstyle=\color{gray},
  stringstyle=\color{green!50!black},
  morestring=[b]',
  morestring=[b]",
  sensitive=true
}

\hypersetup{colorlinks=true, linkcolor=blue, citecolor=blue, urlcolor=blue}

\title{\textbf{Rebuilding an Enterprise Software Development Lifecycle
Around Coding Agents: An Industrial Experience Report
from the London Specialty Insurance Market}}

\author{
Remo H. Jansen\\
\small \texttt{remo.jansen@marsh.com}\\
\small Marsh\\
\small Wexford, Ireland
\and
Sarah Kellerman\\
\small \texttt{sarah.kellerman@marsh.com}\\
\small Marsh\\
\small London, United Kingdom
\and
Barry Owens\\
\small \texttt{barry.owens@marsh.com}\\
\small Marsh\\
\small Sligo, Ireland
\and
Anthony Siggers\\
\small \texttt{anthony.siggers@marsh.com}\\
\small Marsh\\
\small London, United Kingdom
\and
Kiara McFadden\\
\small \texttt{kiara.mcfadden@marsh.com}\\
\small Marsh\\
\small Dublin, Ireland
}

\date{}

\begin{document}
\maketitle

\begin{abstract}
\noindent
Coding agents driven by large language models (LLMs) sharply reduce the marginal
cost of generating software. We report on an industrial project---the delivery of
Broker WorkBench, a specialty insurance and reinsurance placement platform for the
London market---in which a team used this shift to move away from a Scrum-based,
estimation-driven process toward a continuous, agent-assisted lifecycle. We describe
four practices that emerged: (i) encoding traditional delivery roles (refinement,
sizing, status reporting, traceability) as role-specialised agents, and subsequently
retiring rather than automating the ceremonies those agents revealed to be without a remaining
purpose;
(ii) an ``executable discovery'' pipeline in which domain experts build disposable
prototypes that an agent pipeline converts into behaviour-focused backlog items;
(iii) replacing estimation and sprint planning with continuous, pull-based flow and
outcome tracking; and (iv) a verification-centric quality model in which explicit,
machine-checkable constraints (static types, schemas, a rules engine, and automated
tests) serve as the primary correctness gate, complemented by risk-based, layered human
and agent review. Measured
against the project's original Scrum plan, delivery was approximately twelve months
ahead of schedule and at approximately sixty percent of the cost of the larger team it replaced.
We frame these numbers honestly as single-case, uncontrolled observations and devote
a section to threats to validity. Our central argument is that much Agile ceremony is
a proxy for low-bandwidth human communication, and that when producing and testing a
prototype becomes cheaper than estimating it, the proxy loses its justification. We
offer the resulting practices and pitfalls as transferable lessons for engineering
organisations adopting agentic development.
\end{abstract}

\vspace{0.5em}

\section{Introduction}
The economics that shaped modern software process assumed that writing code was the
primary bottleneck: expensive, slow, and bounded by human throughput. Much of the
apparatus of contemporary Agile practice---story-point estimation, sprint planning,
backlog refinement, and burndown tracking---exists to plan around and manage that
scarce resource. LLM-based coding agents change the assumption. When a working slice
of software can be generated in minutes, the bottleneck shifts from \emph{producing}
code to \emph{verifying} it, and to deciding \emph{what} to build.

This paper is an industrial experience report on what happened to one enterprise
team's process when that shift was taken seriously. Rather than using agents to
accelerate an existing Scrum process, the team rebuilt the process around the new
cost structure. We describe the practices that resulted, report quantitative and
qualitative outcomes, and analyse the threats to validity inherent in a single-case
industrial report. We make no claim of a controlled experiment; we claim a
carefully-described, transferable account of one team's transition, in the tradition
of software engineering experience reports~\cite{runeson2009}.

\noindent Our contributions are:
\begin{itemize}[leftmargin=1.4em,itemsep=2pt,topsep=2pt]
  \item A description of four concrete practices for an agent-centric Software Development
        Lifecycle (SDLC) and the
        rationale that led the team to \emph{remove} rather than automate several
        traditional ceremonies.
  \item An ``executable discovery'' pipeline that treats disposable prototypes as
        higher-fidelity requirement artifacts than tickets.
  \item A verification-centric quality model built on explicit, machine-checkable
        constraints, and a candid account of structuring verification as a layered,
        risk-based system of machine checks and adversarial review agents.
  \item An honest, threats-to-validity-aware report of the observed schedule and
        cost outcomes.
\end{itemize}

\section{Background and Related Work}

\paragraph{Agile principles versus practices.}
The Agile Manifesto~\cite{beck2001} articulates four value statements and twelve
principles emphasising individuals and interactions, working software, customer
collaboration, and responding to change. A recurring critique is that organisations
adopt Agile \emph{practices} (ceremonies) while missing the underlying
\emph{principles}, because practices are legible, teachable, and auditable whereas
principles require judgement~\cite{fowler2018}. We build on this distinction: we
argue that several ceremonies are proxies for communication that agents make cheap.

\paragraph{Estimation and Goodhart's Law.}
The ``\#NoEstimates'' discussion questions whether effort estimation adds value
relative to its cost~\cite{duarte2016}. Relatedly, Goodhart's Law---popularised as
``when a measure becomes a target, it ceases to be a good measure''~\cite{strathern1997}
---describes how proxy metrics such as velocity can be optimised at the expense of the
outcome they were meant to track. Empirical work likewise reports that widely used agile
performance metrics such as story points and burndown charts suffer from limited
transparency, standardisation, and accuracy in practice~\cite{pham2024}. Our experience
provides an industrial data point in
which non-linear agent throughput makes point-based estimation not merely low-value
but actively misleading.

\paragraph{LLMs and developer productivity.}
Empirical studies report measurable productivity effects from AI coding assistance
under controlled and field conditions~\cite{peng2023,ziegler2022}. These studies
largely examine \emph{code authoring}. Our report concerns a complementary and
less-studied question: the effect of agentic development on \emph{process and team
organisation}, and on where the verification bottleneck moves.

\paragraph{Agentic development lifecycles.}
Industry practitioners have begun to describe agent-oriented development lifecycles
and the infrastructure they require~\cite{cloudflare2026}. A parallel strand of recent
work argues, independently of our experience, that the binding constraint in agentic
development shifts from code synthesis to specification and verification:
\emph{spec-driven development} treats version-controlled specifications as the contract
substrate between humans and agents~\cite{sdd2026}, and the \emph{Agentic Agile-V}
framework separates exploratory conversation from an implementation contract backed by
acceptance evidence~\cite{koch2026}. Our contribution differs in focusing on
\emph{method and organisation} in a regulated enterprise setting rather than on platform
infrastructure, and in supplying a single-case industrial instance that complements these
largely conceptual and evidence-synthesis accounts. The approach builds on
\emph{dual-track agile}~\cite{trieflinger2021}, which runs a continuous
discovery track alongside a delivery track; we retain both tracks, their separate backlogs,
and the emphasis on continuous discovery. Our variation concerns staffing rather than
structure. Classic dual-track tends to separate a discovery team from a delivery team; we
are instead reducing that separation, with delivery engineers increasingly performing their
own discovery and prototyping and acting partly as product owners. The two tracks and their
backlogs persist, coupled by pull rather than upfront commitment. We present this as an
early, still-unnamed way of working rather than a defined framework.

\section{Context}
Marsh is a large insurance broker; the platform discussed, Broker WorkBench, was built
by Marsh's UK Specialty team to support specialty insurance and reinsurance placement
in the London market---matching risks with market capacity, negotiating terms, and
binding cover across lead markets, digital followers, and pre-arranged follow capacity,
with a human broker approving every placement. The business objective is cycle-time
reduction: London specialty placement has historically taken on the order of two to
four weeks, and the platform aims to compress this to days or hours.\footnote{These
product facts are publicly reported; this paper concerns \emph{how the platform was
built}, not the AI features within it.}

The work took place inside a sanctioned internal engineering-transformation programme
(codenamed MOSAIC) whose remit is to optimise the software development lifecycle using
AI and automation. The reporting team was among the first authorised to fully adopt and
experiment with agentic development, including questioning existing ceremonies rather
than merely augmenting them. This sponsorship is relevant context: the practices below
were sanctioned experiments, not unsanctioned deviations.

We describe this as an early, still-evolving agentic SDLC specific to Broker WorkBench,
and we deliberately avoid presenting it as a finished or named methodology or as a
company-wide standard. One staffing choice is worth stating up front because it shapes
everything that follows: discovery and delivery remain two tracks with two backlogs, coupled
by pull rather than upfront commitment, but we deliberately reduce the separation between the
people who run them. Increasingly the engineers who deliver also perform discovery and
prototyping, moving between shaping intent (discovery) and hardening it into product
(delivery). The emphasis throughout is on reducing handoffs between the tracks rather than
enforcing a team boundary between them.

\section{From Sprints to an Agent-Centric SDLC}

\subsection{Encoding, then dissolving, the proxy machinery}
The team first encoded classic delivery roles as role-specialised agents: a
requirements-refinement agent (combining business-analyst and product-owner tasks); a
story-sizing agent producing point estimates with written justification; and reporting
agents generating delivery-status projections and traceability from live issue and
milestone data. Encoding sizing as an agent clarified that the estimate had no
downstream consumer once the team had stopped committing to sprints and had adopted
continuous pull. Agent throughput proved highly non-linear---nominally trivial tasks
sometimes required many correction iterations, while nominally large tasks occasionally
completed in one---so point estimation added cost without predictive value. The team's
response was not to automate the ceremony but to remove it, retaining only the
reporting agents, because observing flow remained useful.

\subsection{Executable discovery}
The central practice is a pipeline that converts prototypes into backlog items. Domain
experts and product staff build disposable, prompt-driven prototypes in a separate,
\emph{governed} repository. The prototyping environment is deliberately ``on rails'': it
is an opinionated sandbox---an engineer-defined structure with golden-path workflows and
built-in guardrails---carrying context about what the production system already does and
which third parties it integrates, so prototypes probe realistic problems rather than
greenfield ones. As the domain expert builds, a spec-capture agent interviews them and
maintains an evolving functional specification alongside the running code, recording user
intent, edge cases, acceptance criteria, and integration points the prototype itself does
not exercise; business users are prevented from introducing behaviour they have not
documented. When a prototype demonstrates desired behaviour, an agent pipeline reads
the merged prototype changes and associated discussion, extracts the demonstrated
\emph{behaviour}, and generates behaviour-focused issues in the product backlog,
deduplicated and cross-referenced to the prototype for traceability. Prototype
\emph{implementation} is explicitly discarded; the requirement artifact that crosses into
the backlog is the captured functional specification and expected user behaviour---validated
by a running demonstration---rather than a textual ticket subject to lossy interpretation.
This is consistent with spec-driven development, in which the specification, rather than any
particular implementation, is the durable artifact consumed downstream~\cite{sdd2026}.

For transferability, we describe the pipeline at a high level. (1)~\emph{Isolation:} the
prototype code lives in a physically separate repository from the product, so throwaway
code cannot reach production by construction rather than by convention. (2)~\emph{Inputs:}
for a given prototype change the agent reads the originating issue and the pull request
(diff and discussion) from the prototype repository, and additionally captures UI
screenshots of the running prototype through a Playwright integration (via the Model
Context Protocol), so extraction is grounded in observed behaviour rather than inferred
from code alone. (3)~\emph{Extraction and deduplication:} a purpose-built agent,
instructed to distinguish intent from implementation and explicitly not to treat
incidental implementation details as requirements, produces behaviour-focused items that
are deduplicated against the existing backlog and cross-referenced to their source.
(4)~\emph{Human oversight:} the process is not autonomous at either end. Before an item
enters the pipeline, its requirement has already been exercised through direct
engineer--end-user collaboration during the prototyping (``vibe-coding'') phase; after
generation, an engineer reviews each candidate item and routes it to the business-side
product owner for final confirmation that the captured behaviour is the intended one. This
closes the loop: intent becomes verified implementation.

\subsection{From estimation to continuous flow}
With prototypes as requirements and pull replacing sprints, a reporting layer replaces
the planning layer. Instead of burndown against estimates, agents produce a continuous
view of flow from live data (in-progress, blocked, completed, and delay hotspots), and
the team tracks cost and outcomes rather than velocity. Because there is no sprint
commitment to defend, the incentive to game a proxy metric is removed.

One residual estimation need survives: upper-management budget conversations. For these,
an agent still attaches t-shirt sizes to backlog items, and those sizes, combined with the
observed completion rate of pulled items, yield a speculative forecast of remaining
effort. We treat this forecast exactly as we treat the original Scrum estimates---highly
uncertain, useful only for order-of-magnitude budget comparison, and deliberately
disconnected from day-to-day flow or any sprint-like commitment. In practice the
agent-generated sizes track closer to pre-agentic (Scrum-era) velocity than to the
observed agentic throughput, so we do not use them for internal planning and present them
to stakeholders with that explicit caveat.

The one ceremony the team retained is a monthly retrospective. We regard this as
consistent with, rather than contrary to, the agile principle that ``at regular intervals,
the team reflects on how to become more effective, then tunes and adjusts its behaviour
accordingly''---it is a reflection practice, not a planning or estimation control.

\subsection{Team topology}
The delivery unit contracted from a larger, multi-role team (business analysts, a
larger developer group, a dedicated QA function, and a scrum master) to a smaller,
cross-functional unit: a product owner, a small full-stack engineering group, and
direct engagement with end users. We interpret this as a reduction in \emph{handoffs}
rather than a devaluation of roles: analysis expertise is expressed directly through
prototypes and conversation, and quality assurance shifts left into automation and
shared ownership. The smaller team is a consequence of removing indirection, not a goal
set in advance.

\subsection{Verification as the bottleneck: explicit over implicit constraints}
Cheaper, faster generation does not imply cheaper verification; if anything it inverts the
prior balance, because reviewers must now assess code they did not author. This reframing is
echoed in recent accounts of agentic development that identify specification and
verification, rather than synthesis, as the limiting factor~\cite{sdd2026,koch2026}; industry
reports of a ``productivity paradox''---in which individual code-production gains are consumed
by downstream review and verification capacity, an Amdahl's-law effect on the
SDLC---point the same way~\cite{sdd2026}. Absent a curated
context or memory layer, the generating model works only from what the repository and prompt
make explicit, so implicit knowledge is unavailable to it. The team's design response was to
maximise \emph{speed of verification} by making system constraints \emph{explicit} and
machine-checkable rather than \emph{implicit} and runtime-only. Consider an implicit
formulation, in which valid values and relationships are not declared:

\begin{lstlisting}[language=JavaScriptEsx]
async function createOrder(userId, product, status) {
  await db.collection('orders').insertOne({
    userId, product, status, createdAt: new Date(),
  });
  await notifyWarehouse(product);
}
\end{lstlisting}

\noindent An agent (or reviewer) must infer the valid values of \texttt{status}, the
referent of \texttt{userId}, and whether the side effect is required. Making the same
intent explicit constrains generation and enables verification before execution:

\begin{lstlisting}[language=JavaScriptEsx]
type OrderStatus = 'pending' | 'shipped' | 'delivered';

type CreateOrder = {
  userId: string;      // foreign key -> users.id
  product: string;
  status: OrderStatus; // closed set; invalid values are unrepresentable
};

function createOrder(order: CreateOrder): IO<Result<Order, ConstraintError>> {
  return pipe(
    insert('orders', order),                    // typed row; invalid states rejected
    flatMap((o) => notifyWarehouse(o.product)), // effect is explicit and must be handled
  );
}
\end{lstlisting}

\noindent The most consequential constraint, however, was architectural and adopted
early: the core workflow was modelled as a finite state machine \emph{in the database
schema itself}. Each stage of the placement lifecycle is a distinct table, and a row at
one stage cannot exist without a foreign key to the stage that precedes it. Illegal state
transitions are therefore not detected at runtime but are unrepresentable---neither an
agent nor a human can write them.

\begin{lstlisting}[language=SQL]
-- Each workflow stage is its own table; a stage row cannot exist
-- without its predecessor, so illegal transitions are unrepresentable.
CREATE TABLE quote (
  id            UUID PRIMARY KEY,
  submission_id UUID NOT NULL REFERENCES submission(id)  -- no quote without a submission
);

CREATE TABLE bound_line (
  id       UUID PRIMARY KEY,
  quote_id UUID NOT NULL REFERENCES quote(id)            -- cannot bind without a quote
);
\end{lstlisting}

\noindent Enforcing the workflow at the persistence layer improved the quality of
agent-generated code, increased the team's confidence in it, and accelerated
verification, because entire classes of error could not be introduced in the first place.
The remainder of the constraint layer comprises strict static typing without escape
hatches, a declarative business-rules engine encoding domain invariants, linting and
formatting enforced in continuous integration, and end-to-end and component test
suites asserting behaviour. Auxiliary agents police these invariants (e.g.,
identifying untyped escape hatches).

\subsection{Trust, ownership, and layered verification}
Supported by the constraint layer, the team treats verification as something to calibrate
rather than apply as a uniform ritual. When an engineer opens a pull request, they have
already reviewed the change---examining the output of a flawed peer (the agent) rather than
their own from-scratch code---and take ownership of it. Confidence comes from the checks a
change actually survives.

Rather than applying a uniform level of scrutiny to every change, verification responds
to risk. A low-risk change (for example, a label edit) and a high-risk change (an
authentication or financial workflow) warrant different strategies. Verification is
therefore structured as a composable, layered system:

\begin{enumerate}[leftmargin=1.6em,itemsep=2pt,topsep=2pt]
  \item \textbf{Architecture and constraints} that make incorrect implementations
        unrepresentable (the schema-level finite state machine above is one instance).
  \item \textbf{Automated verification}---static typing, the rules engine, linting, tests,
        and CI gates that every change must pass regardless of author or confidence.
  \item \textbf{The owning engineer}, who reviews the change and accepts responsibility
        for it.
  \item \textbf{Specialised adversarial review agents} for higher-risk changes, whose role
        is not to approve but to attempt to falsify confidence in the change---for example
        a security agent probing for injection or authorisation bypasses, a performance
        agent probing for N+1 access or contention, and an architecture agent probing for
        fit. These agents are themselves flawed peers and prove nothing; each is an
        independent, low-cost attempt to surface a specific class of problem, allowing
        verification to be increased without proportionally increasing human attention or
        delivery latency.
\end{enumerate}

\noindent The reframed question is not ``how much process must a change attract?'' but
``what is the cheapest reliable way to gain confidence in this change?''---where the answer
may be a human, an agent, a test, a type, or an architectural constraint that makes the
defect impossible. We report this as a context-specific practice, not a general
recommendation; its safety depends entirely on the strength of the verifiable floor beneath
it.

\section{Results}
We report outcomes relative to the project's \emph{original Scrum plan}---the schedule
and cost baseline the team had formed before adopting the agent-centric lifecycle. We
report these with deliberate caution, and we distinguish predictive estimates (which we
treat sceptically) from retrospective, tooling-derived observations of throughput and
cycle time (on which we place more weight).

\begin{itemize}[leftmargin=1.4em,itemsep=2pt,topsep=2pt]
  \item \textbf{Schedule.} The original plan was constructed conventionally: a
        t-shirt-sized backlog multiplied by measured team velocity, which projected a
        delivery no earlier than mid-2027. Actual go-live was mid-2026, approximately
        twelve months earlier. Scope also increased materially over the period: the team
        absorbed roughly one additional month of agentic execution, and at the observed
        rate one calendar month of agentic delivery corresponded to an estimated three to
        four months of traditional development capacity---itself an internal retrospective
        estimate rather than a controlled measurement. Twelve months is therefore a lower
        bound on the effective saving rather than a point estimate.
  \item \textbf{Cost.} Approximately a sixty percent reduction, computed as a
        like-for-like comparison of fully-loaded run-cost (staff and contractors) over the
        same calendar window. The delivery team roughly halved---from a ``two-pizza'' to a
        ``one-pizza'' team, all fully dedicated to the project---and the smaller,
        agent-assisted team cost approximately sixty percent less to run.
  \item \textbf{Throughput and cycle time.} The same body of backlog items that the
        original plan projected into mid-2027 was completed roughly a year earlier;
        cycle time fell sharply, with some items reported and deployed on the same day.
  \item \textbf{Qualitative.} Elimination of estimation, sprint-planning, refinement,
        and grooming ceremonies; contraction of team size with direct user engagement;
        and a shift toward automated, constraint-based verification with human and
        agent review calibrated to risk.
\end{itemize}

\noindent Table~\ref{tab:beforeafter} summarises the before/after comparison.

\begin{table}[htbp]
\centering
\small
\caption{Before/after summary of the transition from the Scrum baseline to the
agent-centric lifecycle. All figures are single-case and uncontrolled: the entry marked
$^{*}$ is an internal retrospective estimate rather than a measurement, qualitative entries
are descriptive observations rather than metrics from a controlled baseline, and the
before/after contrast is not a controlled experiment.}
\label{tab:beforeafter}
\begin{tabular}{@{}p{0.20\linewidth}p{0.37\linewidth}p{0.37\linewidth}@{}}
\toprule
\textbf{Dimension} & \textbf{Scrum baseline (before)} & \textbf{Agent-centric lifecycle (after)} \\
\midrule
Delivery team shape & Multi-role ``two-pizza'' team: business analysts, a larger developer
group, a dedicated QA function, a scrum master & Cross-functional ``one-pizza'' team: a
product owner, a small full-stack engineering group, direct user engagement \\
\addlinespace
Team size & Baseline & Approximately halved \\
\addlinespace
Delivery timing & Projected no earlier than mid-2027 & Actual go-live mid-2026
($\approx$12 months earlier) \\
\addlinespace
Fully-loaded run cost & Baseline & $\approx$60\% lower (like-for-like, same window) \\
\addlinespace
Effective delivery capacity & $1\times$ (traditional) & $\approx$3--4$\times$ per calendar
month$^{*}$ \\
\addlinespace
Cycle time & Sprint-bounded (not separately recorded) & Sharply reduced; some items
reported and deployed the same day \\
\addlinespace
Planning ceremonies & Estimation, sprint planning, refinement, grooming & Removed; monthly
retrospective retained \\
\addlinespace
Verification & Applied uniformly across changes & Layered and risk-based: machine gates
plus human and agent review \\
\bottomrule
\end{tabular}
\end{table}

\noindent We emphasise a distinction that is easy to lose. The team deliberately stopped
using velocity as a \emph{forward-looking control metric}---a target to plan and commit
against---and we present this as one of the paper's lessons. The throughput and
cycle-time figures above are therefore reported only as \emph{backward-looking,
descriptive observations} of what was delivered, not as an endorsement of velocity as a
management instrument. We place limited evidential weight on the plan-versus-actual
schedule delta itself: the original estimate is likely biased and imprecise, a limitation
that is consistent with---indeed central to---this paper's argument. The retrospective
observation that a fixed set of items was delivered roughly twelve months sooner, with
materially reduced cycle time, is harder to attribute to estimation error than the
headline schedule delta is. These figures are not the result of a controlled comparison,
and we caution against interpreting them causally without the qualifications in
Section~\ref{sec:ttv}.

\section{Threats to Validity}\label{sec:ttv}
We follow a standard construct/internal/external/reliability decomposition~\cite{runeson2009}.

\paragraph{Construct validity.}
The schedule baseline is an \emph{original plan} (t-shirt sizing multiplied by velocity),
not a measured control, and such estimates are uncertain; comparing an estimate to an
actual conflates plan error with process effect. We therefore place limited weight on the
plan-versus-actual schedule delta and more on the retrospective observation that a fixed
set of items was delivered roughly twelve months sooner with sharply reduced cycle time.
The scope increase over the period is acknowledged qualitatively but not precisely
quantified, so the ``lower bound'' on the saving is itself approximate. ``Cost'' and
``schedule'' aggregate heterogeneous inputs; we report approximate figures rather than a
precise cost model. Throughput and cycle-time figures are reported descriptively; the team
deliberately ceased using velocity as a control metric, so these should not be read as
endorsing velocity for planning.

\paragraph{Internal validity.}
Many factors changed simultaneously (tooling, team composition, requirements approach,
and organisational sponsorship), so the observed improvement cannot be attributed to
any single practice. Selection and enthusiasm effects are plausible: a team authorised
to pioneer a new method may outperform for reasons unrelated to the method.
Requirements novelty, domain familiarity accrued over time, and scope differences may
contribute.

\paragraph{External validity.}
This is a single case in a specific regulated domain, team, and organisational context
(explicit executive sponsorship). The trust-based review model in particular may not
transfer to settings with different regulatory, audit, or team-maturity constraints.
The approach also depends heavily on a particular and not-universal profile of domain
expert: someone with enough domain mastery to hold clear, articulable requirements, enough
engagement to stay in the loop, and enough prototyping (vibe-coding) fluency to express
intent as working software. Where that profile is absent, the prototype-as-requirement
mechanism weakens considerably, so the availability of such people is both a critical
enabler and a limit on transferability.

\paragraph{Reliability.}
The account is authored by participants, introducing observer bias. We partially mitigate
this through internal review: the findings, metrics, and reported observations were
reviewed and vetted by the broader MOSAIC and Broker WorkBench teams and by engineering
leadership to confirm their accuracy. Some artifacts (internal agent configurations,
source) cannot be shared for confidentiality reasons, limiting independent replication; we
mitigate this by describing practices at the level of transferable patterns.

\section{Lessons Learned}
\begin{enumerate}[leftmargin=1.6em,itemsep=2pt,topsep=2pt]
  \item When prototyping and testing a hypothesis becomes cheaper than estimating it,
        estimation ceases to add value; removing it also removes the sprint-planning,
        refinement, and grooming that depend on it.
  \item Prefer retiring ceremonies to automating them; encoding a ceremony as an agent
        is a useful way to discover whether it still has a downstream consumer.
  \item Treat disposable prototypes as first-class requirement artifacts, but invest in
        an explicit pipeline that extracts behaviour rather than reusing prototype code.
  \item In agentic development, verification, not authoring, is the bottleneck; making
        constraints explicit and machine-checkable is the highest-leverage investment in
        speed of verification.
  \item Trust-based ownership is safe only atop a strengthened, always-on automated
        gate; confidence must rest on a verifiable floor, not on process alone.
  \item Treat verification as a composable, risk-based system rather than a fixed, uniform
        ritual: combine architectural constraints, automated gates, an owning engineer, and
        specialised adversarial review agents, and ask ``what is the cheapest reliable way
        to gain confidence in this change?''
\end{enumerate}

\section{Conclusion}
Rebuilding an enterprise SDLC around coding agents allowed one team to remove a large
class of coordination ceremony and to deliver substantially ahead of its original plan.
We have argued that much Agile ceremony is a proxy for expensive human communication,
and that agentic development changes the underlying economics enough to make several
proxies unnecessary rather than merely faster. We present the results as a candid,
single-case experience report, with explicit threats to validity, in the hope that the
described practices and pitfalls transfer to other organisations adopting agentic
development. Future work includes multi-team and multi-organisation studies capable of
isolating the contribution of individual practices.

\section*{Acknowledgements}
We thank the MOSAIC programme and the Broker WorkBench team and Dr.~James Uther for their valuable feedback on earlier drafts.

\section*{Competing Interests / Disclosures}
The authors are employees of Marsh. This paper reports on an internal software-engineering
transformation initiative at the company; the authors have no other competing interests to
declare.


\begin{thebibliography}{12}
\bibitem{beck2001} K. Beck et al., ``Manifesto for Agile Software Development,'' 2001.
\bibitem{fowler2018} M. Fowler, ``The State of Agile Software in 2018,''
  martinfowler.com, 2018.
\bibitem{duarte2016} V. Duarte, \emph{NoEstimates: How to Measure Project Progress
  Without Estimating}. Oikosofy, 2016.
\bibitem{strathern1997} M. Strathern, ``Improving Ratings: Audit in the British
  University System,'' \emph{European Review}, vol.~5, no.~3, pp.~305--321, 1997.
\bibitem{peng2023} S. Peng, E. Kalliamvakou, P. Cihon, and M. Demirer, ``The Impact of
  AI on Developer Productivity: Evidence from GitHub Copilot,'' arXiv:2302.06590, 2023.
\bibitem{ziegler2022} A. Ziegler et al., ``Productivity Assessment of Neural Code
  Completion,'' in \emph{MAPS}, 2022.
\bibitem{cloudflare2026} Cloudflare, ``The Agent Development Lifecycle,'' Cloudflare
  Blog, 2026.
\bibitem{runeson2009} P. Runeson and M. H\"ost, ``Guidelines for Conducting and
  Reporting Case Study Research in Software Engineering,'' \emph{Empirical Software
  Engineering}, vol.~14, no.~2, pp.~131--164, 2009.
\bibitem{trieflinger2021} S. Trieflinger, J. M\"unch, B. Heisler, and D. Lang, ``Essential
  Approaches to Dual-Track Agile: Results from a Grey Literature Review,'' in \emph{Software
  Quality Days (SWQD)}, LNBIP, Springer, 2021, pp.~55--69.
\bibitem{sdd2026} J. D\'iaz, J. Gayoso, A. Cimmino, and J. P\'erez, ``Spec-Driven
  Development for Agentic Software Engineering: Harnessing Human--Agent Teamwork,''
  arXiv:2609.00252, 2026.
\bibitem{koch2026} C. Koch, ``Agentic Agile-V: From Vibe Coding to Verified Engineering
  in Software and Hardware Development,'' arXiv:2605.20456, 2026.
\bibitem{pham2024} K. P. Pham and M. Neumann, ``How to Measure Performance in Agile
  Software Development? A Mixed-Method Study,'' arXiv:2407.06357, 2024.
\end{thebibliography}
\end{document}